\documentclass[twocolumn,english,aps,prl,reprint,floatfix,notitlepage,preprintnumbers,footinbib,superscriptaddress]{revtex4-2}
\pdfoutput=1
\usepackage{lmodern}

\usepackage[T1]{fontenc}
\usepackage[latin9]{inputenc}
\usepackage{subfigure,lmodern, amsmath,amssymb, graphicx, pifont, adjustbox, bm, xcolor}
\usepackage{amsfonts}
\usepackage{enumitem}
\usepackage{mathtools}
\usepackage{slashed}
\usepackage{ragged2e}
\usepackage{array}
\usepackage{microtype}
\usepackage{nameref}
\usepackage{hhline,changes}
\usepackage{hyperref}
\hypersetup{hidelinks}
\newcommand{\mysec}[1]{\noindent {\bf #1.}---}

\newcommand{\lam}{\lambda}

\begin{document}
\preprint{KIAS-Q26068}

\title{Missing Five-Point Conditions in Higgs-Portal Dark Matter\\
from Tree-Level Unitarity}

\author{Jaehoon Jeong}
\affiliation{Cosmology, Gravity and Astroparticle Physics Group (CTPU-CGA),
Center for Theoretical Physics of the Universe, Institute for Basic Science (IBS),
Daejeon 34126, Korea}
\author{Pyungwon Ko}
\affiliation{Quantum Universe Center (QUC), KIAS, 85 Hoegi-ro, Seoul 02455, Korea}
\author{Yu-Hui Zheng}
\affiliation{School of Physics, KIAS, 85 Hoegi-ro, Seoul 02455, Korea}

\begin{abstract}
We present a compact test of tree unitarity and determine the associated cutoff scales. Using Higgs-portal (HP) scalar and vector dark matter (SDM and VDM) models as benchmarks, we start from general mass-basis interactions of dimension $\leq4$ without assuming their usual portal operators. In SDM, the missing relation between independent portal couplings first emerges at five points from tree unitarity. Its violation gives a finite cutoff, whereas the infinite-cutoff limit uniquely recovers the usual HP SDM model. In VDM, four-point tree unitarity requires additional degrees of freedom. With one additional scalar as the minimal possibility, four-point conditions establish two orthogonal radial structures but do not constrain their mixed potential couplings. At five points, we determine the missing conditions and finite cutoff scales for their violations. In the infinite-cutoff limit, the additional scalar
sector reproduces the dark-Higgs
realization, whose low-energy description
can avoid the small-vector-mass
singularities of the usual HP VDM model.
\end{abstract}

\maketitle

\mysec{Introduction}
The HP provides one of the most economical renormalizable
connections between the Standard Model (SM) and a dark sector,
with a small number of couplings controlling a broad range of phenomenology.
HP SDM and VDM models provide particularly simple
benchmarks and have motivated extensive studies
~\cite{Silveira:1985rk,McDonald:1993ex,Burgess:2000yq,
Lebedev:2011iqf,Kribs:2022gri}.
For the VDM model, several works introduced an additional
dark-sector scalar, providing gauge-invariant renormalizable realizations
and resolving the problematic high-energy behavior
~\cite{Farzan:2012hh,Baek:2012se,
Duch:2015jta,Ko:2016xwd,Baek:2014jga,Baek:2021luf}.

However, starting from the usual portal operators  fixes
specific relations among the mass-basis Higgs--dark-sector couplings after
electroweak symmetry breaking. We instead begin directly with general interactions of dimension $\leq4$, treat the portal couplings independently, and ask how
high in energy $E$ the theory can remain valid and when the cutoff
can be sent to infinity. To answer it, we adopt tree-level (tree) unitarity; for an
$n$-point amplitude ${\cal M}_n$ at hard fixed angle
~\cite{Cornwall:1974km}, we have
\begin{align}
 \mathcal M_n\lesssim E^{4-n}.
 \label{eq:tree_unitarity}
\end{align}
A violation of this condition defines a finite tree-unitarity cutoff. Phenomenological studies, however, usually test tree unitarity only through
$2\to2$ scattering, missing its full high-$E$ content.

Our analysis relies on two established results. (i) For a finite spectrum of
particles with spin $\leq1$, tree unitarity reconstructs a spontaneously
broken gauge theory (SBGT), supplemented by invariant Abelian-vector 
($V_\mu$) mass terms~\cite{Cornwall:1974km,Jeong:2026dzt}.
(ii) All coupling relations
required by tree unitarity are fully captured by amplitudes up to five
points.\footnote{After imposing the four-point conditions, the
St{\"u}ckelberg formulation reduces all higher-point tree-unitarity
violations to scalar-potential contact terms $Q^{(n)}$. Gauge invariance
determines $Q^{(n+1)}$ recursively from $Q^{(n)}$, so $Q^{(5)}=0$ implies
$Q^{(n)}=0$ for all $n\geq6$, with no independent conditions beyond five
points~\cite{Jeong:2026dzt}.}
The five-point conditions arise only from scalars and vector
longitudinal modes, allowing us to determine the relevant high-\(E\)
behavior entirely from scalar amplitudes through the
St{\"u}ckelberg formulation.

For the five-point analysis, we use the Cartesian basis for the Higgs field, where the leading high-$E$ contributions can be read directly
from local quintic terms, while diagrams containing propagators are
subleading~\cite{Jeong:2025hwj}. Together with the four-point conditions, this provides
a compact test of tree unitarity, from which we determine
the missing coupling relations and finite cutoff scales
for their violations.

In the SDM model, the missing condition first emerges at five points. Its violation yields a finite cutoff; sending it to infinity uniquely reconstructs the HP SDM model. In the VDM model, four-point tree unitarity requires additional degrees of freedom. With one additional scalar as the minimal extension, four-point conditions establish two orthogonal radial structures but do not constrain their mixed potential couplings. Five-point amplitudes determine the missing relations and finite cutoff scales for their violations. In the infinite-cutoff limit, the additional scalar sector reproduces the dark-Higgs realization~\cite{Baek:2012se,Baek:2021luf}.

In the Appendix, we demonstrate that the effective field theory (EFT) obtained by integrating out the heavy dark Higgs reproduces the operator structure of the usual HP VDM model at leading order, but exhibits nonsingular small-vector-mass behavior along the trajectory fixed by matching to its ultraviolet (UV) dark-Higgs theory.

\medskip
\mysec{HP SDM model} Consider the SM spectrum supplemented by a real $Z_2$-odd
scalar $S$.  We work directly with physical mass eigenstates and allow the independent trilinear and quartic Higgs couplings to 
$S$: 
\begin{align}
\mathcal L_S = &
 \frac12 \partial_\mu S \partial^\mu S -\frac12m_S^2S^2
-\frac{\lambda_S}{4!}S^4
\nonumber
\\
& - \frac12 g_{hS}\,hS^2-\frac14\lambda_{hS}\,h^2S^2.
\label{eq:scalar_portal_mass}
\end{align}
At four points, all amplitudes involving $S$ coupled to SM fields are, up to crossing,
\begin{gather}
 \mathcal M(SSSS),\quad
 \mathcal M(hhSS),\quad
 \mathcal M(\bar f f SS),
 \nonumber\\
 \mathcal M(W^+W^-SS),\quad
 \mathcal M(ZZSS),
 \label{eq:scalar_four_classes}
\end{gather}
where $f$ denotes an SM fermion.
The first two amplitudes scale as $E^0$ due to the quartic contact terms.
The fermionic amplitude proceeds through Higgs exchange as
$\mathcal M(\bar f f SS)\sim y_f g_{hS}\,\bar v u/s\sim E^{-1}$. Thus, the nontrivial high-$E$ counting occurs only for longitudinal
vectors.  

In massive spinor-helicity variables~\cite{Arkani-Hamed:2017jhn,Conde:2016vxs,Durieux:2020gip,Liu:2023jbq}, the Higgs-exchange amplitude is
\begin{align}
 \mathcal M(\mathbf 1_B\mathbf 2_BSS)
 =
 \frac{2g_{hS}}{s_{12}-m_h^2}\,
 \frac{\langle \mathbf{12}\rangle[\mathbf{12}]}{v},
 \label{eq:scalar_VVSS}
\end{align}
where $B=W^\pm,Z$ and the bold brackets carry the symmetrized massive little-group indices.
For the longitudinal component, we have
$\langle\mathbf{12}\rangle[\mathbf{12}]/m_B^2\sim E^2/m_B^2$, which is
compensated by the Higgs propagator, so that
\begin{align}
 \mathcal M(W^+W^-SS),\;
 \mathcal M(ZZSS)\sim E^0.
 \label{eq:scalar_VVSS_scaling}
\end{align}
Thus every four-point amplitude satisfies tree unitarity,
$\mathcal M_4\lesssim E^0$, for arbitrary values of $g_{hS}$ and $\lambda_{hS}$. This implies no relation between the two couplings at four points.

We next explore the five-point amplitudes. For computational convenience, we work in the 't Hooft--Feynman gauge for the SM sector. In the Cartesian basis, the SM Higgs doublet is
\begin{align}
 H
 =
 \begin{pmatrix}
  \pi^+\\
  (v+\tilde h-i\pi^0)/\sqrt{2}
 \end{pmatrix},
 \label{eq:higgs_cartesian}
\end{align}
where $v$ is the Higgs vacuum expectation value (vev)
and $\pi^{\pm,0}$ are the Goldstone modes of $W^\pm$
and $Z$, respectively. In the 't Hooft--Feynman gauge, we have
$m_{\pi^\pm}=m_W$, $m_{\pi^0}=m_Z$, and all vector and Goldstone
propagators scale as $E^{-2}$ at high $E$.\footnote{For a generic massive vector $Y_\mu^a$ with its corresponding St{\"u}ckelberg field $\pi_Y^a$, the 't Hooft--Feynman gauge gives
$\langle Y_\mu^aY_\nu^b\rangle=-i\delta^{ab}g_{\mu\nu}/(p^2-m_{Y_a}^2)$ and
$\langle\pi_Y^a\pi_Y^b\rangle=i\delta^{ab}/(p^2-m_{Y_a}^2)$. Thus both propagators scale as $E^{-2}$ at high $E$~\cite{Ruegg:2003ps,Kors:2005uz}.}

The field $h$ in Eq.~\eqref{eq:scalar_portal_mass}
is the radial Higgs fluctuation in the polar basis, giving
\begin{align}
 2H^\dagger H
 =
 (v+\tilde h)^2+2\pi^+\pi^-+(\pi^0)^2
 =
 (v+h)^2 .
 \label{eq:higgs_norm_relation}
\end{align}
For fluctuations $|\tilde h|,|\pi^\pm|,|\pi^0|\ll v$,
we expand $h$ in terms of $\tilde h$:
\begin{align}
 \!\!h
 =
 \tilde h
 +\frac{2\pi^+\pi^-\!+(\pi^0)^2}{2v}
 -\frac{\tilde h\,[2\pi^+\pi^-\!+(\pi^0)^2]}{2v^2}
 +\cdots .
 \label{eq:scalar_radial_expansion}
\end{align}
Substituting Eq.~\eqref{eq:scalar_radial_expansion} into Eq.~\eqref{eq:scalar_portal_mass}, we obtain
\begin{align}
 &\mathcal L_S
 \supset
 -\frac{g_{hS}}{4v}\,
 \left[2\pi^+\pi^-+(\pi^0)^2\right]S^2
 \nonumber\\
 &+
 \frac{1}{4v}
 \left(
 \frac{g_{hS}}{v}-\lambda_{hS}
 \right)
 \tilde h\,
 \left[2\pi^+\pi^-\!+(\pi^0)^2\right]S^2
 +\cdots .
 \label{eq:scalar_higher_contacts}
\end{align}
The first contact term does not violate four-point tree unitarity, while
the second term gives a constant contribution to the five-point amplitude, violating tree unitarity. This term is the only local five-field interaction
generated by the portal couplings. All other five-point
contributions involving $S$ are constructed from lower-point interactions and contain at least one propagator; after imposing the four-point conditions, they scale as $E^{-1}$ or softer at high $E$, respecting tree unitarity.

Consequently, the unique tree-unitarity-violating five-point obstruction is
\begin{align}
 \mathcal M(\pi^+\pi^-\tilde hSS)
 ,\;
 \mathcal M(\pi^0\pi^0\tilde hSS)
 \sim
 \frac{1}{v}
 \left(
 \frac{g_{hS}}{v}-\lambda_{hS}
 \right),
 \label{eq:scalar_five_amplitude}
\end{align}
from which tree unitarity requires
\begin{gather}
g_{hS}=v\lambda_{hS}.
\label{eq:scalar_portal_relation}
\end{gather}
The equivalence theorem~\cite{Bagger:1989fc,Wulzer:2013mza,Cuomo:2019siq} ensures the correspondence
$W_L^\pm\to\pi^\pm$ and $Z_L\to\pi^0$ at high $E$. Thus,
Eq.~\eqref{eq:scalar_five_amplitude} reproduces the high-$E$ behavior of the amplitudes
\begin{align}
 \mathcal M(W_L^+W_L^-hSS),
 \qquad
 \mathcal M(Z_LZ_LhSS).
 \label{eq:scalar_five_physical}
\end{align}

The condition in Eq.~\eqref{eq:scalar_portal_relation} allows us to simplify the interaction terms in Eq.~\eqref{eq:scalar_portal_mass} as
\begin{align}
\mathcal L_S=&
\frac12(\partial S)^2-\frac12m_S^2S^2
-\frac{\lambda_S}{4!}S^4
\nonumber
\\
&
 -\frac{\lambda_{hS}}{2}S^2
 \left(
 H^\dagger H-\frac{v^2}{2}
 \right).
 \label{eq:scalar_linear_portal}
\end{align}
Thus the five-point condition precisely reproduces the
HP interaction for SDM 
with the full SM gauge symmetry~\cite{Silveira:1985rk,McDonald:1993ex,Burgess:2000yq,Arcadi:2019lka}. 

To determine the tree-unitarity cutoff, we define
\begin{align}
 \Delta_{hS}
 \equiv
 \lambda_{hS}-\frac{g_{hS}}{v}.
 \label{eq:scalar_delta}
\end{align}
Eq.~\eqref{eq:scalar_five_amplitude} gives a momentum-independent
high-$E$ amplitude of magnitude $|\Delta_{hS}|/v$ for both
$\pi^+\pi^-\to\tilde hSS$ and $\pi^0\pi^0\to\tilde hSS$.  To compute the cutoff, we use the three-body phase-space
volume~\cite{Kumar:1969jj},
\begin{align}
 \Phi_3(s)=\frac{s}{256\pi^3},
 \label{eq:scalar_phase_space}
\end{align}
at high $E$, neglecting particle masses.
Including the $1/2!$ symmetry factor for the identical $S$
pair, the $2\to3$ cross section is:
\begin{align}
 \sigma(\pi^+\pi^-\to\tilde hSS)
 \sim
 \frac{\Delta_{hS}^{\,2}}{1024\pi^3v^2}
 \simeq
 0.20~{\rm pb}\,\Delta_{hS}^{\,2},
 \label{eq:scalar_cross_section}
\end{align}
which also holds for $\pi^0\pi^0\to\tilde hSS$. By the equivalence theorem,
this reproduces the asymptotic cross sections of
$W_L^+W_L^-\to hSS$ and $Z_LZ_L\to hSS$. For $\Delta_{hS}\neq0$, the cross section
therefore approaches a nonzero constant at high $E$, 
thereby violating tree unitarity.

Since the leading amplitude in
Eq.~\eqref{eq:scalar_five_amplitude} is independent of
kinematics, it populates only the $J=0$ initial partial wave.  Imposing the cross section bound (see Appendix)
\begin{align}
 \sum_{N\neq i}\sigma_{i \to N}^{J}
\lesssim
\frac{4\pi}{s}(2J+1),
 \label{eq:iN_bound}
\end{align}
we get the tree-unitarity saturation scale
\begin{align}
 \Lambda_{\rm TU}
 =
 \frac{64\pi^2v}{|\Delta_{hS}|}
 \simeq
 \frac{155~{\rm TeV}}{|\Delta_{hS}|}.
 \label{eq:scalar_unitarity_scale}
\end{align}
Thus a measured mismatch between $g_{hS}$ and $\lambda_{hS} v$ [see Eq.~\eqref{eq:scalar_portal_relation}]  directly
determines the scale at which the minimal mass-basis description loses tree unitarity. {\it Above this scale, either new degrees of freedom must enter for a weakly coupled UV completion, or the theory enters a strongly coupled regime.}

\medskip
\mysec{HP VDM model}
We begin with general mass-basis interactions of dimension $\leq4$ of a real singlet
vector $V_\mu$ with independent Higgs-vector
couplings,
\begin{align}
 \mathcal L_V
 =&
 -\frac14 V_{\mu\nu}V^{\mu\nu}
 +\frac12m_V^2V_\mu V^\mu+\frac{\lam_V}{24}(V^\mu V_\mu)^2
 \nonumber\\
 &
 +\frac12g_{hV}\,hV_\mu V^\mu
 +\frac14\lambda_{hV}\,h^2V_\mu V^\mu.
 \label{eq:vector_portal_mass}
\end{align}
Note that the usual HP VDM model~\cite{Kribs:2022gri,Arcadi:2023vector}
contains only three independent parameters
and is a restricted subset of
Eq.~\eqref{eq:vector_portal_mass}. We discuss its small-vector-mass behavior in the Appendix.
The relevant four-point amplitudes
of Eq.~\eqref{eq:vector_portal_mass},
up to crossing, are
\begin{gather}
    \mathcal M(VVVV),\quad
    \mathcal M(hhVV),\quad
    \mathcal M(\bar f f VV),
    \nonumber
    \\
    \mathcal M(W^+W^-VV),\quad
    \mathcal M(ZZVV).
\end{gather}

Next, we define the St{\"u}ckelberg field $\pi_V$
for $V_\mu$ through the replacement~\cite{Ruegg:2003ps,Kors:2005uz}:
\begin{align}
 V_\mu
 \to
 V_\mu-\frac{1}{m_V}\partial_\mu\pi_V .
 \label{eq:vector_stuck}
\end{align}
Inserting Eqs.~\eqref{eq:scalar_radial_expansion}
and~\eqref{eq:vector_stuck}
into Eq.~\eqref{eq:vector_portal_mass}, we get
\begin{align}
 \!\!\!\mathcal L_V
 \supset&\;
 \frac12(\partial_\mu\pi_V)^2
 +\frac{\lambda_V}{24m_V^4}(\partial_\mu\pi_V)^4
 \nonumber\\
 &+
 \frac{g_{hV}}{2m_V^2}\,
 \tilde h(\partial_\mu\pi_V)^2
 +\frac{\lambda_{hV}}{4m_V^2}\,
 \tilde h^2(\partial_\mu\pi_V)^2
 \nonumber\\
 &+
 \frac{g_{hV}}{4m_V^2v}
 \left[
 2\pi^+\pi^-+(\pi^0)^2
 \right]
 (\partial_\mu\pi_V)^2
 +\cdots .
 \label{eq:vector_stuck_interactions}
\end{align}

For four-point tree unitarity,
we first examine the leading high-$E$
behavior of $\mathcal M(\pi_V\pi_V\pi_V\pi_V)$,
\begin{align}
 \mathcal M(\pi_V\pi_V\pi_V\pi_V)
 \sim
 \frac{\lambda_V E^4}{m_V^4},
\end{align}
leading to the four-point condition $\lambda_V=0$.
Next, we examine
\begin{gather}
 \mathcal M(\tilde h\tilde h\pi_V\pi_V)
 \sim
 E^2
 \left(
 \frac{g_{hV}^2}{4m_V^4}
 -
 \frac{\lambda_{hV}}{2m_V^2}
 \right),
 \\
 \mathcal M(\pi^+\pi^-\pi_V\pi_V)
 ,\;
 \mathcal M(\pi^0\pi^0\pi_V\pi_V)
 \sim
 -\frac{g_{hV}}{2m_V^2v}\,E^2,
 \label{eq:vector_growth}
\end{gather}
leading to the four-point conditions
\begin{align}
 \lambda_{hV}
 =
 \frac{g_{hV}^2}{2m_V^2},\qquad
 g_{hV}=0.
 \label{eq:vector_four_conditions}
\end{align}
These conditions imply that, apart from the trivial
decoupling limit ($g_{hV}=\lambda_{hV}=0$),
the spectrum supplemented by only $V_\mu$
cannot satisfy four-point tree unitarity.

To retain tree unitarity, we must require
$\lam_V=0$, since the $E^4$ growth
from the vector quartic interaction
cannot be cancelled by additional
scalar or vector exchanges.
Scalar exchanges grow at most as $E^2$,
while vector exchanges capable of
cancelling the $E^4$ growth would require
derivative cubic couplings involving
two identical vectors $V_\mu$,
forbidden by the antisymmetry in
particle species required by tree
unitarity~\cite{Cornwall:1974km,Jeong:2026dzt}.
With $\lam_V=0$, the remaining $E^2$
growth in Eq.~\eqref{eq:vector_growth}
can be cancelled by a neutral scalar coupled to both the
$V_LV_L$ and electroweak longitudinal
sectors.
This justifies the introduction of
one additional neutral scalar
as the minimal extension.\footnote{
Previous studies introduced an additional
dark-sector scalar in tree-unitary
hidden-$U(1)$ realizations of the HP VDM model
~\cite{Lebedev:2011iqf,Baek:2012se,
Farzan:2012hh,Duch:2015jta,
Ko:2016xwd,Baek:2014jga,Baek:2021luf}.
Here, we establish the necessity of
the minimal scalar extension directly
from four-point tree unitarity,
without assuming a gauge-invariant
realization.
}

To determine the enlarged scalar sector
required by tree unitarity,
let $\chi_i$, $i=1,2$, denote the two
neutral scalar mass eigenstates.
We consider their couplings to
$W^\pm,Z,V$ and their general scalar
potential up to quartic order,
while only one linear combination
of $\chi_i$ couples to SM fermions,
defining the Higgs direction.

Even in the electroweak bosonic sector, the Higgs direction must reproduce the SM Higgs couplings to \(W^\pm\) and \(Z\). To impose this structure, it is convenient to begin with the electroweak Goldstones and dark St{\"u}ckelberg in a polar basis, where the gauge structure is manifest~\cite{Jeong:2025hwj,Jeong:2026dzt}. Referring to them as $\sigma^{\pm,0}$ and $\sigma_V$,
we cast the most general couplings of two scalars $\chi_i$ to the
electroweak and dark longitudinal modes as~\footnote{After imposing the four-point conditions that reconstruct the
vector gauge structure, the most general renormalizable neutral-scalar
dependence of an electroweak vector mass term can be parametrized as
$\frac12 m_B^2(1+2a_i\chi_i/v+a_{ij}\chi_i\chi_j/v^2)B_\mu B^\mu$~\cite{Jeong:2026dzt}.
The St{\"u}ckelberg formulation
$B_\mu\to B_\mu-\partial_\mu\sigma_B/m_B$ cancels the overall $m_B^2$
in the longitudinal sector~\cite{Ruegg:2003ps,Kors:2005uz}. The dark-vector sector follows by the replacements
$B_\mu\to V_\mu$, $v\to v_\phi$, and
$(a_i,a_{ij})\to(b_i,b_{ij})$.   }
\begin{align}
 \mathcal L_{\rm long}
 \supset&
 \frac12
 \left(
 1+\frac{2a_i}{v}\chi_i+\frac{a_{ij}}{v^2}\chi_i\chi_j
 \right)
 \left[
 2|\partial_\mu\sigma^+|^2
 +(\partial_\mu\sigma^0)^2
 \right]
 \nonumber\\
 &+
 \frac12
 \left(
 1+\frac{2b_i}{v_\phi}\chi_i+\frac{b_{ij}}{v_\phi^2}\chi_i\chi_j
 \right)
 (\partial_\mu\sigma_V)^2 ,
 \label{eq:vector_general_long}
\end{align}
with sums over repeated scalar indices implicit. We factor out the electroweak vev $v$ in the SM sector, as required to reproduce the SM Higgs couplings, and choose a reference scale $v_\phi$ in the dark sector so that $a_i$, $b_i$, $a_{ij}$, and $b_{ij}$ are dimensionless.

Next, consider the high-$E$ behavior of the amplitude
${\cal M}(\sigma^+\sigma^-\chi_i\chi_j)$. It receives a contact contribution
proportional to $a_{ij}s/v^2$ and $t$- and $u$-channel Goldstone-exchange
contributions proportional to $a_i a_j(t+u)/v^2$. Using momentum
conservation $t+u\sim-s$ at high $E$, we get
\begin{align}
 \mathcal M(\sigma^+\sigma^-\chi_i\chi_j)
 \sim
 \frac{s}{v^2}
 \left(
 a_{ij}-a_i a_j
 \right),
 \label{eq:vector_four_example}
\end{align}
which requires $a_{ij}=a_i a_j$ for tree unitarity. The same cancellation in
$\sigma_V\sigma_V\to\chi_i\chi_j$ gives
$b_{ij}=b_i b_j$, while the mixed amplitude
${\cal M}(\sigma^+\sigma^-\sigma_V\sigma_V)$ requires cancellation of the
$E^2$ scalar-exchange contribution. Thus, we have
\begin{align}
 a_{ij}=a_i a_j,
 \qquad
 b_{ij}=b_i b_j ,
 \qquad
 a_i b_i=0 .
 \label{eq:vector_four_sum_rules}
\end{align}
The first two relations in Eq.~\eqref{eq:vector_four_sum_rules} turn the
two derivative couplings in Eq.~\eqref{eq:vector_general_long} into
perfect squares:
\begin{align}
 1+\frac{2a_i}{v}\chi_i+\frac{a_{ij}}{v^2}\chi_i\chi_j
 &=
 \left(
 1+\frac{a_i}{v}\chi_i
 \right)^2,
 \nonumber\\
 1+\frac{2b_i}{v_\phi}\chi_i+\frac{b_{ij}}{v_\phi^2}\chi_i\chi_j
 &=
 \left(
 1+\frac{b_i}{v_\phi}\chi_i
 \right)^2 .
 \label{eq:vector_perfect_squares}
\end{align}
Thus the electroweak Goldstones couple to $a_i\chi_i$, while the dark
St{\"u}ckelberg couples to $b_i\chi_i$.
The last relation
$a_i b_i=0$ in Eq.~\eqref{eq:vector_four_sum_rules} states that the
coefficient vectors $a_i$ and $b_i$ are orthogonal. Four-point tree unitarity requires
$a_i a_i=1$, as follows from
$\mathcal M(\sigma^+\sigma^-\sigma^0\sigma^0)
\sim (1-a_i a_i)s/v^2$.
In contrast, only the ratio
$b_i/v_\phi$ enters the dark
longitudinal sector, so we choose
$b_i b_i=1$ by redefining $v_\phi$. Together with $a_i b_i=0$, we define
$h=a_i\chi_i$ and $\phi=b_i\chi_i$, giving the orthogonal transformation
\begin{align}
 \begin{pmatrix}
 h\\ \phi
 \end{pmatrix}
 =
 \begin{pmatrix}
 a_1&a_2\\
 b_1&b_2
 \end{pmatrix}
 \begin{pmatrix}
 \chi_1\\ \chi_2
 \end{pmatrix}.
 \label{eq:scalar_redefinitions}
\end{align}

Inserting Eqs.~\eqref{eq:vector_perfect_squares} and
\eqref{eq:scalar_redefinitions} into Eq.~\eqref{eq:vector_general_long},
we get
\begin{align}
 \mathcal L_{\rm long}
 \supset&
 \frac12
 \left(
 1+\frac{h}{v}
 \right)^2
 \left[
 2|\partial_\mu\sigma^+|^2
 +(\partial_\mu\sigma^0)^2
 \right]
 \nonumber\\
 &+
 \frac12
 \left(
 1+\frac{\phi}{v_\phi}
 \right)^2
 (\partial_\mu\sigma_V)^2 .
 \label{eq:vector_radial_structure}
\end{align}
Thus four-point tree unitarity identifies two scalar combinations, $h$ and
$\phi$, which are mixtures of the mass eigenstates $\chi_i$.

Next, we consider the most general renormalizable
mixed-scalar and pure-$\phi$ interactions,
\footnote{We omit the pure-$h$ interactions, whose
couplings are already fixed by the SM Higgs potential.}
\begin{align}
 \mathcal L_{\rm mix+\phi}
 =&
 -\mu^2h\phi
 -\frac12g_{2h\phi}h^2\phi
 -\frac12g_{h2\phi}h\phi^2
 \nonumber\\
 &
 -\frac{1}{3!}\lambda_{3h\phi}h^3\phi
 -\frac{1}{3!}\lambda_{h3\phi}h\phi^3
 -\frac14\lambda_{2h2\phi}h^2\phi^2
 \nonumber\\
 &
 -\frac12m_{\phi}^2\phi^2
 -\frac{g_{\phi}}{3!}\phi^3
 -\frac{\lambda_{\phi}}{4!}\phi^4.
 \label{eq:vector_general_potential}
\end{align}
As in the SDM case, four-point tree unitarity imposes
no constraints on these scalar-potential couplings;
such constraints first arise at five points.

To evaluate the five-point conditions, we use the
dark St{\"u}ckelberg field $\pi_V$ in the Cartesian basis:
\begin{align}
 (v_\phi+\phi)^2
 &=
 (v_\phi+\tilde\phi)^2+\pi_V^2,
 \label{eq:vector_cartesian}
\end{align}
together with Eq.~\eqref{eq:higgs_norm_relation}.
Expanding Eq.~\eqref{eq:vector_cartesian}, we obtain
\begin{align}
 \phi
 &=
 \tilde\phi
 +\frac{\pi_V^2}{2v_\phi}
 -\frac{\tilde\phi\,\pi_V^2}{2v_\phi^2}
 +\cdots .
 \label{eq:vector_radial_expansion}
\end{align}
We note again that, after imposing the four-point conditions,
five-point exchange diagrams containing propagators scale as
$E^{-1}$ or softer. Therefore, the five-point
obstructions reside only in the local quintic terms
generated by inserting
Eqs.~\eqref{eq:scalar_radial_expansion}
and~\eqref{eq:vector_radial_expansion}
into the scalar potential.

Next, we define
\begin{gather}
 \Delta_1
 \equiv
 g_{2h\phi}-\frac{\mu^2}{v},
 \quad
 \Delta_2
 \equiv
 g_{h2\phi}-\frac{\mu^2}{v_\phi},
 \nonumber\\
 \Delta_3
 \equiv
 \lambda_{3h\phi},
 \quad
 \Delta_4
 \equiv
 \lambda_{h3\phi},
 \quad
 \Delta_5
 \equiv
 \lambda_{2h2\phi}
 -\frac{\mu^2}{vv_\phi},
 \label{eq:vector_deltas}
\end{gather}
and
\begin{gather}
 \!\!\!\!\Sigma_1
 \equiv
 \frac{3m_\phi^2-g_\phi v_\phi}{8v_\phi^3},
 \;\;\;\;
 \Sigma_2
 \equiv
 -\frac{6m_\phi^2-3g_\phi v_\phi
 +\lambda_\phi v_\phi^2}{12v_\phi^3}.
 \label{eq:vector_sigmas}
\end{gather}
Then, from Eq.~\eqref{eq:vector_general_potential},
we extract a sufficient set of independent quintic contact terms:
\begin{align}
 &\mathcal L_{\rm mix+\phi}^{(5)}
 \supset{}
 -\frac{2\pi^+\pi^-+(\pi^0)^2}{4v}
 \nonumber\\
 &
 \times\bigg[
 \frac{(\Delta_1\tilde h+\Delta_2\tilde\phi)\pi_V^2}{v_\phi}
 +\frac{\Delta_4}{3}\tilde\phi^3
 +\left(\Delta_5-\frac{\Delta_2}{v}\right)
 \tilde h\tilde\phi^2
 \bigg]
 \nonumber\\
 &-\frac{\pi_V^2}{4v_\phi}
 \bigg[
 \frac{\Delta_3}{3}\tilde h^3
 +\left(\Delta_5-\frac{\Delta_1}{v_\phi}\right)
 \tilde h^2\tilde\phi
 \bigg]
 \nonumber\\
 &+\Sigma_1\tilde\phi\pi_V^4
 +\Sigma_2\tilde\phi^3\pi_V^2.
 \label{eq:vector_five_contacts}
\end{align}

Each term generates momentum-independent five-point
amplitudes with distinct external-state configurations.
Tree unitarity therefore requires
$\Delta_{1,2,3,4,5}=\Sigma_{1,2}=0$,
or equivalently,
\begin{gather}
 g_{2h\phi}
 =
 \frac{\mu^2}{v},
 \quad
 g_{h2\phi}
 =
 \frac{\mu^2}{v_\phi},
 \quad
 \lambda_{3h\phi}
 =
 \lambda_{h3\phi}
 =0,
 \nonumber\\
 \lambda_{2h2\phi}
 =
 \frac{\mu^2}{vv_\phi},
 \quad
 g_{\phi}
 =
 v_\phi\lambda_{\phi}
 =
 \frac{3m_{\phi}^2}{v_\phi}.
 \label{eq:vector_five_conditions}
\end{gather}
Defining
$\lambda_{H\Phi}\equiv\mu^2/(vv_\phi)$
and
$\lambda_\Phi\equiv m_\phi^2/(2v_\phi^2)$,
we introduce
\begin{align}
 \Phi
 &=
 \frac{1}{\sqrt{2}}
 \left(
 v_\phi+\tilde{\phi}-i\pi_V
 \right).
 \label{eq:vector_doublets}
\end{align}

Using the Higgs doublet in Eq.~\eqref{eq:higgs_cartesian},
we find that the mixed and pure-$\phi$
interactions take the form
\begin{align}
 \mathcal L_{\rm mix+\phi}
 =&
 -\lambda_{H\Phi}
 \left(
 H^\dagger H-\frac{v^2}{2}
 \right)
 \left(
 \Phi^\dagger\Phi-\frac{v_\phi^2}{2}
 \right)
 \nonumber\\
 &
 -\lambda_\Phi
 \left(
 \Phi^\dagger\Phi-\frac{v_\phi^2}{2}
 \right)^2,
 \label{eq:vector_scalar_portal}
\end{align}
Then, together with the SM Higgs potential\footnote{
The SM Higgs potential term, $-\lambda_H(H^\dagger H-v^2/2)^2$,
does not affect the mixed-scalar
five-point conditions,
so we omit it from
Eq.~\eqref{eq:vector_scalar_portal}.
However, its contributions are included
in the low-energy EFT analysis
(see Appendix).}, the interactions in
Eqs.~\eqref{eq:vector_radial_structure}
and~\eqref{eq:vector_scalar_portal}
reconstruct the SBGT structure,
respecting the full SM and dark gauge
symmetries~\cite{Jeong:2026dzt}. In this realization, the mass of $V_\mu$ is generated by spontaneous
symmetry breaking of the complex scalar $\Phi$, with
$m_V=g_V v_\phi$, where $g_V$ denotes the dark gauge
coupling~\cite{Farzan:2012hh,Baek:2012se,Baek:2021luf}.
The low-energy EFT obtained by integrating out
the heavy dark Higgs $\phi$ reproduces
the usual HP VDM interactions at leading order, but exhibits nonsingular small-vector-mass
behavior along the UV-matched trajectory (see Appendix).

In VDM, violating the five-point conditions also implies
a finite tree-unitarity cutoff scale.
As a representative one-parameter deformation, take
$\Delta_{1,2,3,4},\Sigma_{1,2}=0$
while keeping $\Delta_5\neq0$. Then,
Eq.~\eqref{eq:vector_five_contacts} gives
\begin{align}
 \left|
 \mathcal M(
 \pi^0\tilde\phi
 \to
 \pi^0\tilde h\tilde\phi)
 \right|
 &\sim
 \frac{|\Delta_5|}{v},
 \nonumber\\
 \left|
 \mathcal M(
 \pi_V\tilde h
 \to
 \pi_V\tilde h\tilde\phi)
 \right|
 &\sim
 \frac{|\Delta_5|}{v_\phi}.
 \label{eq:vector_delta5_amplitudes}
\end{align}
For the two processes, we obtain the cross sections
\begin{align}
 \sigma_h
 \sim
 \frac{\Delta_5^2}{512\pi^3v^2},
 \quad\;
 \sigma_\phi
 \sim
 \frac{\Delta_5^2}{512\pi^3v_\phi^2},
 \label{eq:vector_delta5_cross_sections}
\end{align}
respectively. Using the $J=0$ cross section bound in
Eq.~\eqref{eq:iN_bound}, we derive
\begin{align}
 \Lambda_{\rm TU}^{(\Delta_5)}
 =
 \frac{32\sqrt{2}\,\pi^2}{|\Delta_5|}
 \min(v,v_\phi).
 \label{eq:vector_delta5_scale}
\end{align}
The remaining violations of the conditions in
Eqs.~\eqref{eq:vector_deltas} and~\eqref{eq:vector_sigmas}
similarly generate constant $2\to3$ amplitudes
and finite saturation scales.

\medskip
\mysec{Discussion}We have presented a compact test of tree unitarity,
using the HP SDM and VDM models as benchmarks.
Starting from general interactions of dimension $\leq4$ without assuming the usual portal operators,
we combine four-point conditions with the
St{\"u}ckelberg formulation and Cartesian basis,
where the five-point obstructions can be read directly
from local quintic interactions.
This allows us to determine the missing coupling relations
and finite cutoff scales without computing all five-point
exchange diagrams.

For the SDM model, four-point tree unitarity
imposes no relation between $g_{hS}$
and $\lambda_{hS}$.
The missing condition first emerges at
five points, and its violation yields
the finite cutoff in
Eq.~\eqref{eq:scalar_unitarity_scale}.
In the infinite-cutoff limit,
$g_{hS}=v\lambda_{hS}$ uniquely
reconstructs the HP SDM model.
Thus, the $hS^2$ interaction alone
does not establish the usual portal
structure.
The process $B_LB_L\to hSS$
$(B=W^\pm,Z)$, relevant to
vector-boson fusion
~\cite{ParticleDataGroup:2024},
provides a direct amplitude-level
probe of the missing relation.

For the VDM model, four-point tree unitarity
excludes nontrivial vector-only interactions,
requiring additional degrees of freedom.
With one neutral scalar as the minimal extension,
the four-point conditions establish two
orthogonal radial structures.
The missing relations among the mixed potential
couplings of the two radial scalars
are first captured at five points,
yielding finite cutoff scales for their violation,
as illustrated by
Eq.~\eqref{eq:vector_delta5_scale}.
In the infinite-cutoff limit,
these conditions reconstruct
Eq.~\eqref{eq:vector_scalar_portal}
and hence reproduce the dark-Higgs
realization~\cite{Farzan:2012hh,
Baek:2012se,Baek:2021luf}.

In the Appendix, we show that
the low-energy EFT obtained by integrating
out the heavy dark Higgs reproduces
the usual HP VDM interactions at leading
order, but exhibits nonsingular
small-vector-mass behavior along the UV-matched trajectory.

Starting from general interactions of dimension $\leq4$, the two examples (SDM and VDM) demonstrate that
a compact four- and five-point tree-unitarity test
can diagnose missing interactions, necessary particle
content, and tree-unitarity cutoff scales. As natural future directions, our analysis can be
extended to other dark matter models to determine their
tree-unitarity cutoff scales and the interactions or
particle content required by tree unitarity.
It would also be interesting to investigate whether
additional particles and their interactions can delay
or even eliminate tree-unitarity violation in general
EFTs with higher-dimensional operators.

\medskip
\mysec{Acknowledgement}J.J. is supported by IBS under the project code IBS-R018-D3.
P.K. is supported by the KIAS Individual Grant (QP021402) through the
Quantum Universe Center at the Korea Institute for Advanced Study (KIAS),
and by the National Research Foundation of Korea (NRF) funded by the
Ministry of Education, Science and Technology (RS-2025-24803289).
Y.-H.Z. is supported by the KIAS Individual Grant (PG096402) through the
School of Physics at KIAS.

\bibliographystyle{apsrev4-2}
\bibliography{higgs_portal_five_point}

@article{Ruegg:2003ps,
    author = "Ruegg, Henri and Ruiz-Altaba, Marti",
    title = "{The Stueckelberg Field}",
    eprint = "hep-th/0304245",
    archivePrefix = "arXiv",
    reportNumber = "UGVA-DPT-04-1106",
    doi = "10.1142/S0217751X04019755",
    journal = "Int. J. Mod. Phys. A",
    volume = "19",
    pages = "3265--3348",
    year = "2004"
}

@article{Kribs:2022gri,
    author = "Kribs, Graham D. and Lee, Gabriel and Martin, Adam",
    title = {{Effective field theory of St{\"u}ckelberg vector bosons}},
    eprint = "2204.01755",
    archivePrefix = "arXiv",
    primaryClass = "hep-ph",
    doi = "10.1103/PhysRevD.106.055020",
    journal = "Phys. Rev. D",
    volume = "106",
    number = "5",
    pages = "055020",
    year = "2022"
}

@article{Kors:2005uz,
    author = "Kors, Boris and Nath, Pran",
    title = "{Aspects of the Stueckelberg Extension}",
    eprint = "hep-ph/0503208",
    archivePrefix = "arXiv",
    primaryClass = "hep-ph",
    reportNumber = "DESY-05-044, MIT-CTP-3612, NUB-TH-3254",
    doi = "10.1088/1126-6708/2005/07/069",
    journal = "JHEP",
    volume = "07",
    pages = "069",
    year = "2005"
}

@article{Jacob:1959at,
    author = "Jacob, M. and Wick, G. C.",
    title = "{On the General Theory of Collisions for Particles with Spin}",
    journal = "Annals Phys.",
    volume = "7",
    pages = "404--428",
    year = "1959",
    doi = "10.1016/0003-4916(59)90051-X"
}

@book{Taylor:1972,
    author    = "Taylor, John R.",
    title     = "{Scattering Theory: The Quantum Theory of Nonrelativistic Collisions}",
    publisher = "John Wiley \& Sons",
    address   = "New York",
    year      = "1972"
}

@article{ParticleDataGroup:2024,
    author = "Navas, S. and others",
    collaboration = "Particle Data Group",
    title = "{Review of Particle Physics}",
    journal = "Phys. Rev. D",
    volume = "110",
    number = "3",
    pages = "030001",
    year = "2024",
    doi = "10.1103/PhysRevD.110.030001"
}

@article{Kumar:1969jj,
    author = "Kumar, Rajendra",
    title = "{Covariant Phase-Space Calculations of n-Body Decay and Production Processes}",
    journal = "Phys. Rev.",
    volume = "185",
    pages = "1865--1875",
    year = "1969",
    doi = "10.1103/PhysRev.185.1865"
}

@article{Jeong:2025hwj,
    author = "Jeong, Jaehoon",
    title = "{No gauge cancellation at high energy in the five-vector $R_\xi$ gauge}",
    eprint = "2502.13633",
    archivePrefix = "arXiv",
    primaryClass = "hep-ph",
    doi = "10.1103/PhysRevD.111.076031",
    journal = "Phys. Rev. D",
    volume = "111",
    pages = "076031",
    year = "2025"
}

@article{Silveira:1985rk,
    author = "Silveira, Vanda and Zee, A.",
    title = "{Scalar Phantoms}",
    reportNumber = "DOE-ER-40048-13 P5",
    doi = "10.1016/0370-2693(85)90624-0",
    journal = "Phys. Lett. B",
    volume = "161",
    pages = "136--140",
    year = "1985"
}

@article{McDonald:1993ex,
    author = "McDonald, John",
    title = "{Gauge Singlet Scalars as Cold Dark Matter}",
    eprint = "hep-ph/0702143",
    archivePrefix = "arXiv",
    reportNumber = "IFM-13-93",
    doi = "10.1103/PhysRevD.50.3637",
    journal = "Phys. Rev. D",
    volume = "50",
    pages = "3637--3649",
    year = "1994"
}

@article{Burgess:2000yq,
    author = "Burgess, C. P. and Pospelov, Maxim and ter Veldhuis, Tonnis",
    title = "{The Minimal Model of Nonbaryonic Dark Matter: A Singlet Scalar}",
    eprint = "hep-ph/0011335",
    archivePrefix = "arXiv",
    primaryClass = "hep-ph",
    doi = "10.1016/S0550-3213(01)00513-2",
    journal = "Nucl. Phys. B",
    volume = "619",
    pages = "709--728",
    year = "2001"
}

@article{Arcadi:2019lka,
    author = "Arcadi, Giorgio and Djouadi, Abdelhak and Raidal, Martti",
    title = "{Dark Matter through the Higgs Portal}",
    eprint = "1903.03616",
    archivePrefix = "arXiv",
    primaryClass = "hep-ph",
    doi = "10.1016/j.physrep.2019.11.003",
    journal = "Phys. Rept.",
    volume = "842",
    pages = "1--180",
    year = "2020"
}

@article{Lebedev:2011iqf,
    author = "Lebedev, Oleg and Lee, Hyun Min and Mambrini, Yann",
    title = "{Vector Higgs-Portal Dark Matter and the Invisible Higgs}",
    eprint = "1111.4482",
    archivePrefix = "arXiv",
    primaryClass = "hep-ph",
    doi = "10.1016/j.physletb.2012.01.029",
    journal = "Phys. Lett. B",
    volume = "707",
    pages = "570--576",
    year = "2012"
}

@article{Farzan:2012hh,
    author = "Farzan, Yasaman and Rezaei Akbarieh, Amin",
    title = "{VDM: A Model for Vector Dark Matter}",
    eprint = "1207.4272",
    archivePrefix = "arXiv",
    primaryClass = "hep-ph",
    doi = "10.1088/1475-7516/2012/10/026",
    journal = "JCAP",
    volume = "10",
    pages = "026",
    year = "2012"
}

@article{Baek:2012se,
    author = "Baek, Seungwon and Ko, P. and Park, Wan-Il and Senaha, Eibun",
    title = "{Higgs Portal Vector Dark Matter: Revisited}",
    eprint = "1212.2131",
    archivePrefix = "arXiv",
    primaryClass = "hep-ph",
    doi = "10.1007/JHEP05(2013)036",
    journal = "JHEP",
    volume = "05",
    pages = "036",
    year = "2013"
}

@article{Baek:2021luf,
    author = "Baek, Seungwon and Ko, P. and Park, Wan-Il",
    title = "{Addendum to `Invisible Higgs decay width versus dark matter direct detection cross section in Higgs portal dark matter models'}",
    eprint = "2112.11983",
    archivePrefix = "arXiv",
    primaryClass = "hep-ph",
    doi = "10.1103/PhysRevD.105.015007",
    journal = "Phys. Rev. D",
    volume = "105",
    number = "1",
    pages = "015007",
    year = "2022"
}

@article{Duch:2015jta,
    author = "Duch, M. and Grzadkowski, B. and McGarrie, M.",
    title = "{A Stable Higgs Portal with Vector Dark Matter}",
    eprint = "1506.08805",
    archivePrefix = "arXiv",
    primaryClass = "hep-ph",
    doi = "10.1007/JHEP09(2015)162",
    journal = "JHEP",
    volume = "09",
    pages = "162",
    year = "2015"
}

@article{Arkani-Hamed:2017jhn,
    author = "Arkani-Hamed, Nima and Huang, Tzu-Chen and Huang, Yu-tin",
    title = "{Scattering Amplitudes for All Masses and Spins}",
    eprint = "1709.04891",
    archivePrefix = "arXiv",
    primaryClass = "hep-th",
    doi = "10.1007/JHEP11(2021)070",
    journal = "JHEP",
    volume = "11",
    pages = "070",
    year = "2021"
}

@article{Conde:2016vxs,
    author = "Conde, Eduardo and Marzolla, Andrea",
    title = "{Lorentz Constraints on Massive Three-Point Amplitudes}",
    eprint = "1601.08113",
    archivePrefix = "arXiv",
    primaryClass = "hep-th",
    doi = "10.1007/JHEP09(2016)041",
    journal = "JHEP",
    volume = "09",
    pages = "041",
    year = "2016"
}

@article{Durieux:2020gip,
    author = "Durieux, Gauthier and Kitahara, Teppei and Machado, Camila S. and Shadmi, Yael and Weiss, Yaniv",
    title = "{Constructing Massive On-Shell Contact Terms}",
    eprint = "2008.09652",
    archivePrefix = "arXiv",
    primaryClass = "hep-ph",
    doi = "10.1007/JHEP12(2020)175",
    journal = "JHEP",
    volume = "12",
    pages = "175",
    year = "2020"
}

@article{Liu:2023jbq,
    author = "Liu, Hao-Lin and Ma, Teng and Shadmi, Yael and Waterbury, Michael",
    title = "{An EFT Hunter's Guide to Two-to-Two Scattering: HEFT and SMEFT On-Shell Amplitudes}",
    eprint = "2301.11349",
    archivePrefix = "arXiv",
    primaryClass = "hep-ph",
    doi = "10.1007/JHEP05(2023)241",
    journal = "JHEP",
    volume = "05",
    pages = "241",
    year = "2023"
}

@article{Cornwall:1974km,
    author = "Cornwall, John M. and Levin, David N. and Tiktopoulos, George",
    title = "{Derivation of Gauge Invariance from High-Energy Unitarity Bounds on the S Matrix}",
    doi = "10.1103/PhysRevD.10.1145",
    journal = "Phys. Rev. D",
    volume = "10",
    pages = "1145",
    year = "1974",
    note = "[Erratum: Phys. Rev. D 11, 972 (1975)]"
}

@article{Bagger:1989fc,
    author = "Bagger, Jonathan and Schmidt, Carl",
    title = "{Equivalence Theorem Redux}",
    doi = "10.1103/PhysRevD.41.264",
    journal = "Phys. Rev. D",
    volume = "41",
    pages = "264",
    year = "1990"
}

@article{Wulzer:2013mza,
    author = "Wulzer, Andrea",
    title = "{An Equivalent Gauge and the Equivalence Theorem}",
    eprint = "1309.6055",
    archivePrefix = "arXiv",
    primaryClass = "hep-ph",
    doi = "10.1016/j.nuclphysb.2014.05.021",
    journal = "Nucl. Phys. B",
    volume = "885",
    pages = "97--126",
    year = "2014"
}

@article{Cuomo:2019siq,
    author = "Cuomo, Giulio and Vecchi, Luca and Wulzer, Andrea",
    title = "{Goldstone Equivalence and High Energy Electroweak Physics}",
    eprint = "1911.12366",
    archivePrefix = "arXiv",
    primaryClass = "hep-ph",
    doi = "10.21468/SciPostPhys.8.5.078",
    journal = "SciPost Phys.",
    volume = "8",
    pages = "078",
    year = "2020"
}

@article{Jeong:2026dzt,
    author = "Jeong, Jaehoon and Ko, Pyungwon and Zheng, Yu-Hui",
    title = "{Explicit conditions for diagnosing tree-level unitarity}",
    eprint = "2605.12057",
    archivePrefix = "arXiv",
    primaryClass = "hep-ph",
    reportNumber = "KIAS-Q26005",
    doi = "10.1007/JHEP10(2026)073",
    journal = "JHEP",
    volume = "10",
    pages = "073",
    year = "2026"
}

@article{Arcadi:2023vector,
    author = "Arcadi, Giorgio and
              Criado, Juan Carlos and
              Djouadi, Abdelhak",
    title = "{Iteration on the Higgs
              portal for vector dark
              matter and its effective
              field theory description}",
    eprint = "2312.14052",
    archivePrefix = "arXiv",
    primaryClass = "hep-ph",
    doi = "10.1103/PhysRevD.109.075005",
    journal = "Phys. Rev. D",
    volume = "109",
    pages = "075005",
    year = "2024"
}

@article{Baek:2014jga,
    author = "Baek, Seungwon and Ko, P. and Park, Wan-Il",
    title = "{Invisible Higgs Decay Width vs. Dark Matter Direct Detection Cross Section in Higgs Portal Dark Matter Models}",
    eprint = "1405.3530",
    archivePrefix = "arXiv",
    primaryClass = "hep-ph",
    doi = "10.1103/PhysRevD.90.055014",
    journal = "Phys. Rev. D",
    volume = "90",
    number = "5",
    pages = "055014",
    year = "2014"
}

@article{Ko:2016xwd,
    author = "Ko, P. and Yokoya, Hiroshi",
    title = "{Search for Higgs portal DM at the ILC}",
    eprint = "1603.04737",
    archivePrefix = "arXiv",
    primaryClass = "hep-ph",
    doi = "10.1007/JHEP08(2016)109",
    journal = "JHEP",
    volume = "08",
    pages = "109",
    year = "2016"
}

@article{EliasMiro:2012,
    author = "Elias-Miro, Joan and Espinosa, Jose R. and Giudice, Gian F. and Lee, Hyun Min and Strumia, Alessandro",
    title = "{Stabilization of the Electroweak Vacuum by a Scalar Threshold Effect}",
    eprint = "1203.0237",
    archivePrefix = "arXiv",
    primaryClass = "hep-ph",
    doi = "10.1007/JHEP06(2012)031",
    journal = "JHEP",
    volume = "06",
    pages = "031",
    year = "2012"
}

@article{Arcadi:2020reappraisal,
    author = "Arcadi, Giorgio and Djouadi, Abdelhak and Kado, Marumi",
    title = "{The Higgs-portal for vector dark matter and the effective field theory approach: A reappraisal}",
    eprint = "2001.10750",
    archivePrefix = "arXiv",
    primaryClass = "hep-ph",
    doi = "10.1016/j.physletb.2020.135427",
    journal = "Phys. Lett. B",
    volume = "805",
    pages = "135427",
    year = "2020"
}

\medskip
\noindent {\bf Appendix}

\noindent
{\it Cross section bound---}To derive the bound of Eq.~\eqref{eq:iN_bound}, consider a two-scalar
initial state $i$ with both particles having the same mass $m$. In the
center-of-mass frame with collision energy $E=\sqrt{s}$, the partial-wave
expansion for the process $i\to i$ is~\cite{Jacob:1959at}
\begin{gather}
\mathcal M_{ii}(s,\theta)
=
\frac{16\pi}{\beta_i}
\sum_{J=0}^{\infty}
(2J+1)a_J P_J(\cos\theta),
\label{eq:app-pw}
\end{gather}
where $\theta$ is the scattering angle and
$\beta_i=\sqrt{1-4m^2/s}$ is the speed of each scalar. Here, $a_J$ is
defined through the $S$-matrix element
$S^J_{ii}=1+2ia_J$ in the angular-momentum basis.

Then, in each angular momentum $J$, the total cross section for the
initial state $i$ and the cross section for $i\to i$ are~\cite{Taylor:1972}
\begin{gather}
(\sigma_{\rm tot}^J,\sigma_{i\to i}^J)
=
\frac{16\pi}{s\beta_i^2}(2J+1)
\,({\rm Im}\,a_J,|a_J|^2).
\label{eq:app-cross-sections}
\end{gather}
Using unitarity of the $S$ matrix, we have
\begin{gather}
0
\leq
1-|S_{ii}^J|^2
=
4\left({\rm Im}\,a_J-|a_J|^2\right)
\leq1.
\end{gather}
Thus the $J$-specific cross section for final states $N\neq i$ satisfies
\begin{gather}
\sum_{N\neq i}\sigma_{i \to N}^{J}=\sigma^J_{\rm tot}-
\sigma^J_{i\to i}
\lesssim
\frac{4\pi}{s}(2J+1),
\label{eq:app-inelastic-bound}
\end{gather}
at high $E$.

\medskip
\noindent
{\it Small-vector-mass behavior of the usual HP VDM model---}
The usual HP VDM model~\cite{Kribs:2022gri,Arcadi:2023vector} is described by
\begin{align}
 \mathcal L_V^{(0)}
 =&-\frac14 V_{\mu\nu}V^{\mu\nu}
 +\frac12 m_0^2 V_\mu V^\mu
 +\frac{\lambda_V^{(0)}}{24}(V^\mu V_\mu)^2
 \nonumber\\
 &+\frac{\lambda_{HV}^{(0)}}{2}
 H^\dagger H V_\mu V^\mu.
 \label{eq:usual_HP_VDM}
\end{align}
After electroweak symmetry breaking,
matching Eq.~\eqref{eq:usual_HP_VDM}
to Eq.~\eqref{eq:vector_portal_mass}
gives
$m_0^2=m_V^2-vg_{hV}/2$,
$\lambda_V^{(0)}=\lambda_V$, and
$\lambda_{HV}^{(0)}=g_{hV}/v=\lambda_{hV}$.
Thus, the usual HP VDM model is a
three-parameter subset of our general
four-parameter model.

At fixed effective portal couplings,
Eq.~\eqref{eq:usual_HP_VDM} exhibits singular behavior
in the small-$m_V$ limit.
The first example is the invisible Higgs decay 
$h\to VV$~\cite{Baek:2021luf}.
From the interaction
$g_{hV}hV_\mu V^\mu/2$, we obtain
\begin{align}
&\Gamma(h\to VV)
\nonumber\\
&=\frac{g_{hV}^2m_h^3}{128\pi m_V^4}
\left(1-\frac{4m_V^2}{m_h^2}
+\frac{12m_V^4}{m_h^4}\right)
\sqrt{1-\frac{4m_V^2}{m_h^2}}.
 \label{eq:app-usual-vdm-width}
\end{align}
Thus, the decay width diverges as $m_V^{-4}$
in the limit $m_V\to0$ with fixed couplings.

The second example is the longitudinal amplitude at high $E$:
\begin{align}
 \mathcal M(\pi^+\pi^-\pi_V\pi_V)
 \sim-\frac{\lambda_{hV}s}{2m_V^2},
\end{align}
where we use the computation logic used in the main text
with $g_{hV}=v\lambda_{hV}$ of Eq.~\eqref{eq:usual_HP_VDM}.
This implies a perturbative-unitarity
cutoff $\Lambda_{\rm PU}\sim
m_V/\sqrt{|\lambda_{hV}|}$.
This scale therefore imposes
a lower bound
$m_V\gtrsim\sqrt{|\lambda_{hV}|}E$
at a fixed energy $E$~\cite{Arcadi:2023vector}.

Both constraints arise in the limit
$m_V\to0$ with fixed effective
portal couplings. By contrast, the dark-Higgs realization admits a smooth massless limit, a property that should be inherited by its low-energy EFT. We now examine how this property is realized through the matching relations, allowing access to the small-\(m_V\) region.

\medskip
\noindent
{\it Low-energy EFT of the dark-Higgs realization---}
As implied in the main text, the dark longitudinal term
in Eq.~\eqref{eq:vector_radial_structure}
arises from the vector interaction
$\frac12m_V^2(1+\phi/v_\phi)^2V_\mu V^\mu$.
Together with the scalar interactions in
Eq.~\eqref{eq:vector_scalar_portal}
and the pure-Higgs potential, we have
\begin{gather}
\begin{aligned}
 \mathcal L\supset&
 -\lambda_\Phi
 \left(v_\phi\phi+\frac{\phi^2}{2}\right)^2
 +\frac{J}{v_\phi}
 \left(v_\phi\phi+\frac{\phi^2}{2}\right)
 \\
 &-\lambda_H
 \left(H^\dagger H-\frac{v^2}{2}\right)^2,
 \end{aligned}
 \nonumber\\
 \mbox{with}\;\; J=\frac{m_V^2}{v_\phi}V_\mu V^\mu
 -\lambda_{H\Phi}v_\phi
 \left(H^\dagger H-\frac{v^2}{2}\right).
\end{gather}
For a heavy dark Higgs with $E^2\ll m_\phi^2$,
the full equation of motion for $\phi$
can be solved algebraically at zero-derivative
order ($\Box\phi\simeq0$), yielding
\begin{align}
 v_\phi\phi+\frac{\phi^2}{2}
 =\frac{v_\phi J}{m_\phi^2},
\end{align}
where $m_\phi^2=2\lambda_\Phi v_\phi^2$.
Remarkably, this solution includes all
nonlinear $\phi$ interactions and yields
$J^2/(2m_\phi^2)$ exactly at zero-derivative
tree level. Thus, the low-energy EFT becomes
\begin{align}
 \mathcal L_{\rm eff}\supset{}&
 -\left(\lambda_H
 -\frac{\lambda_{H\Phi}^2}{4\lambda_\Phi}\right)
 \left(H^\dagger H-\frac{v^2}{2}\right)^2
 \nonumber\\
 &-\frac{\lambda_{H\Phi}m_V^2}{m_\phi^2}
 V_\mu V^\mu
 \left(H^\dagger H-\frac{v^2}{2}\right)
 \nonumber\\
 &+\frac{\lambda_\Phi m_V^4}{m_\phi^4}
 (V_\mu V^\mu)^2+\cdots,
 \label{eq:app-effective-hp}
\end{align}
where $\cdots$ denotes higher-derivative
corrections.
The first term exhibits a negative threshold
correction $-\lambda_{H\Phi}^2/(4\lambda_\Phi)$
to the Higgs quartic coupling, which may
improve electroweak vacuum stability~\cite{EliasMiro:2012,Duch:2015jta}.

Eq.~\eqref{eq:app-effective-hp} reproduces
the operator structure of the usual HP VDM
model at leading order~\cite{Arcadi:2020reappraisal,Arcadi:2023vector}, with
\begin{align}
 g_{hV}
 =v\lambda_{hV}
 =-\frac{2\lambda_{H\Phi}v m_V^2}{m_\phi^2},
 \quad
 \lambda_V
 =\frac{24\lambda_\Phi m_V^4}{m_\phi^4}.
 \label{eq:app-dark-higgs-matching}
\end{align}
 These relations determine the $m_V$ dependence
of the effective couplings, which is crucial
for the nonsingular small-$m_V$ behavior
of the decay width and perturbative-unitarity scale.
Indeed, in the EFT in Eq.~\eqref{eq:app-effective-hp},
the limit $m_V\to0$ with the fixed parameters
$v_\phi$, $\lambda_\Phi$, and $\lambda_{H\Phi}$
yields
\begin{align}
 \Gamma(h\to VV)
 \sim
 \frac{\lambda_{H\Phi}^2v^2m_h^3}
 {32\pi m_\phi^4},
 \quad
 \Lambda_{\rm PU}
 \sim
 \frac{m_\phi}{\sqrt{2|\lambda_{H\Phi}|}}.
 \label{eq:app-dark-higgs-massless}
\end{align}
These expressions hold at leading order
in the heavy-dark-Higgs expansion,
where $\Lambda_{\rm PU}$ is inferred
from the EFT scattering amplitude in the regime $E\ll m_\phi$.
Thus, the fixed-coupling small-mass
singularities of the usual HP VDM model
are absent along this UV-matched trajectory.

At fixed $m_V$ and finite nonzero effective couplings
$\lambda_{hV}$ and $\lambda_V$,
the matching relations imply
\begin{align}
 \lambda_{H\Phi}
 =-\frac{\lambda_{hV}}{2}\left(\frac{m_\phi}{m_V}\right)^2,
 \quad
 \lambda_\Phi
 =\frac{\lambda_V}{24}\left(\frac{m_\phi}{m_V}\right)^4.
 \label{eq:app-dark-higgs-decoupling}
\end{align}
Thus, the mass hierarchy $m_\phi/m_V$ cannot be
arbitrarily large within the perturbative regime of the
dark-Higgs realization. Conversely, keeping the scalar-potential
couplings finite and perturbative suppresses both effective
vector couplings as the mass hierarchy increases.

\end{document}